\documentclass[12pt,letterpaper]{article}
\usepackage[margin=1.25in,includefoot]{geometry}
\usepackage[T1]{fontenc}\usepackage{lmodern}
\usepackage{amsmath,amssymb,amsthm,booktabs,array,setspace,graphicx,float,xcolor,multicol}
\usepackage[hidelinks]{hyperref}
\newtheorem{theorem}{Theorem}
\newtheorem{lemma}{Lemma}

\newtheorem{proposition}{Proposition}
\newcommand{\D}{\mathcal D}
\newcommand{\Lx}{\mathcal L}
\newcommand{\Sx}{\mathcal S}

\newcommand{\Best}{\operatorname{best}}
\title{\vspace{-2ex}\textbf{How Much Separability Does Typewise Top Trading Cycles Need?}}
\author{Pengbo Wang\\Sun Yat-sen University}\date{December 2026}
\begin{document}
\maketitle\vspace{-2em}
\begin{abstract}
When agents exchange several types of indivisible objects, under what preferences can each type be cleared separately? We characterize the largest product domain containing all separable lexicographic preferences on which individual rationality, strategy-proofness, non-bossiness, and unanimity are compatible. A preference is admissible precisely when its best bundle in each rectangular menu containing the agent's endowment can be selected independently by type, using rankings conditional on retaining her other endowed objects. On this domain the unique rule applies top trading cycles in each type using these rankings. Our necessity proof links a unilateral report in one type to a beneficial change in another type's assignment. The largest common domain strictly contains ordinary separable preferences except in the two-agent, two-type and degenerate cases. Requiring the common domain to accommodate independent reassignments of initial property rights restores ordinary separability.
\end{abstract}

\section{Introduction}
An employee who holds a work shift and a parking permit may want to exchange both. Two separate exchange markets are straightforward to operate: an employee ranks the shifts and permits, and each market clears by top trading cycles (TTC). Yet the most desirable parking permit may depend on the shift. The same tension arises in trading seminar times and presentation topics, or in exchanging houses and cars. Which interactions between preferences over different types of objects are compatible with separate exchange?

Initial property rights restrict the comparisons that matter for exchange. In single-type TTC a trader can keep her own object by ranking it first. When these options are available independently across types, a trader who prefers her initial bundle to any alternative can retain that bundle. Her ranking of two other bundles may depend on how their objects are combined, yet this dependence does not affect her choice from the menus induced by separate exchange. The question is which such preference interactions can be admitted without creating incentives to misreport.

The classical housing market of Shapley and Scarf (1974) contains a single type of object. With strict preferences, TTC implements the unique strict-core allocation (Roth and Postlewaite, 1977); it is strategy-proof (Roth, 1982) and non-bossy (Miyagawa, 2002). Ma (1994) and Svensson (1999) characterize TTC by Pareto efficiency, individual rationality, and strategy-proofness; Takamiya (2001) gives a characterization based instead on ontoness, individual rationality, and group strategy-proofness.

With several types, even separable preferences can make individual rationality, strategy-proofness, and Pareto efficiency incompatible (Konishi et al., 2001; see also Moulin, 1995). Pápai (2003) characterizes segmented trading-cycle rules for multi-object exchange. Wako (2005) introduces the commoditywise competitive allocation by running exchange separately in each type. Klaus (2008) shows that the resulting typewise TTC mechanism is second-best incentive compatible: no strategy-proof mechanism Pareto dominates it. Anno and Kurino (2016) study the incentive rationale for separate matching markets. These results motivate a characterization with a weaker efficiency requirement. Extending Takamiya's approach, Feng, Klaus, and Klijn (2024) characterize typewise TTC using unanimity (UN), individual rationality (IR), strategy-proofness (SP), and non-bossiness (NB). Their Theorems 1 and 2 establish uniqueness on the full separable lexicographic and separable domains, respectively. Their Theorem 3 establishes impossibility on the unrestricted strict domain even without NB; Appendix F also rules out extending the reference rule under IR and SP (Theorem 4) or SP and NB (Corollary 4). They ask whether separability is maximal and seek natural extensions (Sections 3.2--3.3, pp.~242--243). We determine the exact extension boundary.

We characterize the unique largest product-domain extension of the full separable lexicographic domain. Our condition uses a trader's choice from rectangular menus: one available set of houses, one available set of cars, and every combination of the two. These menus are anchored by the trader's property rights, since each includes her own house and car. The condition requires the favorite bundle to be assembled from the favorite object in each component menu. For each type, the relevant ranking compares its objects while keeping the trader's original objects in the other types. We call this property \emph{endowment-anchored choice separability}. Full separability requires the entire ranking within a type to be independent of other types; the new restriction permits conditional reversals that leave the anchored menu choices unchanged.

The main theorem establishes two claims. First, every mechanism satisfying the four axioms on a product-domain extension of the reference domain can admit only preferences that meet the anchored-choice condition. Second, for every domain that retains the reference rankings and satisfies this condition, there is exactly one such mechanism: run TTC separately by type, using the endowment-based rankings. The theorem therefore identifies both the boundary of feasible preference extensions and the allocation rule on every domain within that boundary.

The necessity argument relies on a cross-type incentive problem. Imagine that agent 2 can change the set of cars available to agent 1 by altering only her car report. If agent 1 then chooses a different house from an unchanged house menu, agent 2 may receive a better house because the housing transaction now follows a different trading cycle. For a trader who gives houses priority over cars, a beneficial change in the housing assignment suffices to make the car misreport profitable. We construct this connection for every failure of the anchored-choice condition. To apply it to an arbitrary candidate mechanism, we first use the known reference-domain characterization, strategy-proofness, and non-bossiness to pin down the menu, selected bundle, and full allocation when one trader reports a new preference. We then show that the same property owner can control one type's menu and benefit from an assignment change in another, even when the original menus involve different owners.

The resulting domain has a useful reporting interpretation. A single favorite bundle in a given rectangle can always be encoded by a lexicographic report chosen for that rectangle. An interface based on fixed marginal orders must preserve choices when the other traders' reports change. Endowment-anchored choice separability is precisely the condition that enables such a fixed representation. The endowment-axis orders thus carry the choice information needed for separate exchange, even for admissible nonseparable rankings.

We obtain two further conclusions about the role of ownership. When every trader must be drawn from the same preference domain, any ranking must satisfy the condition at all the actual endowed bundles. The largest common domain equals the separable domain for two agents and two types, but strictly contains it when there are more agents or more types (and both numbers are at least two). If the same common domain must remain admissible under arbitrary independent re-pairings of the initial objects across types, ordinary separability becomes necessary again. Thus the extra latitude for nonseparable preferences is tied to the initial property-rights structure.

Conditional lexicographic approaches permit interactions across types when type priorities are fixed (Sikdar et al., 2017; Feng et al., 2024, Section 3.2), and extend to multiple objects per type (Sikdar et al., 2019). Our reference domain permits every type priority. Feng (2025) characterizes coordinatewise TTC using coordinatewise efficiency, individual rationality, and strategy-proofness. In other exchange settings, Coreno and Feng (2026) identify a maximal domain where Pareto and individual-good efficiency coincide, while Manjunath and Westkamp (2026) characterize domains for marginal rules with responsive preferences. Goel and Tamura (2026, Theorems 1--2) identify single-type domains on which TTC is uniquely characterized through individual rationality, pair efficiency, and strategy-proofness. Our characterization instead retains a rich reference domain and determines admissible interactions among types through choices from endowment-anchored menus.

Section 2 introduces the model and states the characterization. Section 3 first shows why an admissible extension cannot expand a trader's reference TTC menu, and then establishes necessity, existence, and uniqueness. Section 4 characterizes common domains and the consequences of requiring them to accommodate changes in ownership.

\section{Model and result}
There are $n$ agents $N=\{1,\ldots,n\}$ and $m$ types $T=\{1,\ldots,m\}$. Each type contains one indivisible object initially owned by each agent. Label an object by its owner within that type; thus $e_i=(i,\ldots,i)$ denotes agent $i$'s publicly known endowment. A bundle is $x=(x_1,\ldots,x_m)\in X=N^m$. An allocation is a profile of bundles $z=(z_i)_{i\in N}$ such that for each type, the assigned objects form a permutation of $N$. Each preference $R_i$ is a strict total order $\succ_i$ over bundles, and agents care only about their own bundles. There are no transfers.

For two types, $(h,c)$ denotes house $h$ and car $c$.

\subsection{The reference domain and the admissible domains}

\noindent\textbf{Separable preferences.} Write $\Sx$ for the set of separable strict preferences: there are strict orders over each type such that componentwise weak improvement, with at least one strict improvement, implies strict improvement of the bundle. Equivalently, the conditional ordering of objects in any type does not depend on the objects in other types. 

\noindent\textbf{Lexicographic preferences.} The set $\Lx\subseteq\Sx$ consists of all separable lexicographic preferences, in which the highest-priority type where two bundles differ determines their comparison. Both arbitrary independent marginal orders and every ordering of the type priorities are allowed in $\Lx$.

For each agent the designer fixes an admissible set $\D_i$ containing $\Lx$; the endowment-dependent boundary $\D_i^*$ defined below contains $\Sx$. The endowments and the reporting domains remain fixed across all profiles.

We consider a product domain $\D=\prod_{i\in N}\D_i$ containing $\Lx^N$ (in particular, it may contain $\Sx^N$). A deterministic rule $f$ maps each preference profile to an allocation. The four requirements are:

\begin{description}
\item[Individual rationality (IR).] $f_i(R)\succeq_i e_i$ for every agent and profile.
\item[Strategy-proofness (SP).] If $R_i$ is the true ranking, then $f_i(R_i,R_{-i})\succeq_i f_i(R'_i,R_{-i})$ for every report $R'_i\in\D_i$.
\item[Non-bossiness (NB).] If changing only $i$'s report leaves $f_i$ unchanged, then the entire allocation is unchanged.
\item[Unanimity (UN).] If the agents' most preferred bundles together form a feasible allocation, that allocation is chosen.
\end{description}
A rule is onto if every feasible allocation is attained at some profile. On the domains considered, UN implies onto, as any feasible allocation can be made unanimously best using lexicographic reports. Conversely, SP, NB and onto imply UN: begin at a profile implementing the unanimously best allocation and replace each report by the corresponding true one in turn. SP ensures that the agent keeps her unique top, and NB keeps the entire allocation fixed at each step (Feng et al., 2024, Lemma 1).

\subsection{An anchored rectangle and a trader's choices}
\begin{samepage}Consider the following preference matrix for a two-type market with three agents. Its entries are ranks, so that a smaller number represents a preferred bundle. The relevant comparisons are in the row and column at the endowment, here $(1,1)$:
\[
\begin{array}{c|rrr}
 & C_1&C_2&C_3\\\hline
H_1&4&2&7\\
H_2&6&5&9\\
H_3&3&1&8
\end{array}
\]
\end{samepage}
The car axis fixes row $H_1$, giving $2\succ1\succ3$; the house axis fixes column $C_1$, giving $3\succ1\succ2$. A menu $\{1,3\}\times\{1,2\}$ contains four cells, including the endowment. Its true best is $(3,2)$, which also arises by taking the best available object on each of these two fixed axes. The same axes are used to evaluate every rectangle containing the endowment.

\noindent\textbf{Definition 1 (Endowment-axis order).} For any strict preference $R_i$, define the \emph{endowment-axis order} $\succ_i^t$ for type $t$ by
\[
a\succ_i^t b \quad\Longleftrightarrow\quad
(a,e_i^{-t})\succ_i (b,e_i^{-t}),
\]
where the notation inserts the displayed object at coordinate $t$ and retains the endowment at every other coordinate. 

\noindent\textbf{Definition 2 (Anchored rectangle).} A product menu $M=\prod_{t\in T}M_t$ is \emph{anchored at $e_i$} if $i\in M_t\subseteq N$ for all $t$. 

\noindent\textbf{Definition 3 (Endowment-anchored choice separability).} Fix a strict ranking $R_i$. In each component menu $M_t$, let $x_t$ be the favorite object according to the endowment-axis order $\succ_i^t$. The ranking belongs to $\D_i^*$ if, for every rectangle $M$ anchored at $e_i$,
\begin{equation}
\Best_{R_i}(M)=(x_1,\ldots,x_m).
\label{eq:anchor}
\end{equation}
Here $\Best$ denotes the unique favorite in a finite set. We refer to rankings in $\D_i^*$ as endowment-anchored choice separable.

\noindent\textbf{Definition 4 (Endowment-axis TTC).} Define \emph{endowment-axis TTC} to apply ordinary TTC to each type using the profile of endowment-axis orders and combine the resulting typewise allocations. On all separable profiles it is the ordinary typewise TTC rule of Feng et al.

\begin{theorem}\label{thm:main}
Let $\D=\prod_{i\in N}\D_i$ be any product domain containing $\Lx^N$. A mechanism satisfying IR, SP, NB, and UN (equivalently, IR, SP, NB, and ontoness) on $\D$ exists if and only if $\D_i\subseteq\D_i^*$ for every $i$. Whenever it exists, it is unique and equals endowment-axis TTC.
\end{theorem}
In particular, $\prod_i\D_i^*$ is the unique largest admissible product domain containing the reference domain, and therefore also among extensions of the full separable domain. The theorem allows conditional preference reversals whenever they preserve the anchored choices. The condition can be tested directly from each trader’s ranking and endowment. In the degenerate cases $n=1$ (no exchange) or $m=1$ (ordinary TTC), all strict preferences are separable and the statement reduces immediately to the familiar case.

\noindent\textbf{Example 1 (Admissibility depends on ownership).} Suppose $n=m=2$ and agent 1 ranks
\[
(1,1)\succ (2,2)\succ (2,1)\succ (1,2).
\]
Both endowment-axis orders place object 1 first. Every menu containing $(1,1)$ has $(1,1)$ as its favorite, so the preference belongs to $\D_1^*$. However, in type 1 the ranking of objects 1 and 2 reverses when the type-2 object changes from 1 to 2. Thus $R_1\notin\Sx$. This preference does not belong to $\D_2^*$, since its full-menu choice disagrees with its orders evaluated at $(2,2)$. The example illustrates why the initial endowment must enter the domain description.

\noindent\textbf{Example 2 (Trade with nonseparable preferences).} The larger domain permits nontrivial trade by a nonseparable trader. In a two-agent market, let agent 1 rank $12\succ11\succ21\succ22$ and agent 2 rank $21\succ22\succ11\succ12$. The first ranking reverses the car order between houses 1 and 2, but passes all four rectangles at anchor $11$. The second is a houses-first reference ranking. Both prefer their own house and the other's car on their respective axes. The house market consists of two self-cycles and the car market has a two-cycle, giving $(12,21)$. Holding agent 2's report fixed, agent 1 can obtain only $11$ or $12$, and receives her favorite; the symmetric menu for agent 2 is $\{21,22\}$. Both keep their house and improve their car relative to the endowment.

\subsection{Menu representation and equivalent test}
Let $C_{R_i}(M)$ denote $R_i$'s favorite of an anchored rectangle. For every particular rectangle there exists a reference ranking $L_i\in\Lx$ whose favorite is the same: make the coordinates of $C_{R_i}(M)$ its individual marginal tops. The distinction is whether the reference report depends on the menu. In both statements below, $M$ ranges over all rectangles anchored at $e_i$, and $L_i$ over $\Lx$:
\[
\begin{array}{ll}
\text{Menu-specific report:} & \forall M\;\exists L_i:\quad C_{R_i}(M)=C_{L_i}(M),\\[3pt]
\text{Fixed report:} & \exists L_i\;\forall M:\quad C_{R_i}(M)=C_{L_i}(M).
\end{array}
\] If the latter holds, apply it first to all rectangles in which a single type can vary and all others are fixed at $e_i$. Two-element component menus reveal each pairwise comparison involving the endowment; larger such menus reveal the relative order among all objects ranked above it. Consequently the fixed reference report and the axis order choose the same maximum of every component menu containing $i$. Hence $C_{R_i}(M)$ is the vector of axis maxima for every anchored rectangle. Conversely, when \eqref{eq:anchor} holds, one reference report with the axis orders represents these choices simultaneously. (Comparisons between two objects both below the endowment do not need to be identified from anchored menus.)

The contrast is visible even with two agents and two types. At endowment $11$, the rankings below have the same axes $1\succ2$ in both types, yet the favorite of the full rectangle differs.
\begin{center}\small
\begin{tabular}{lccc}
\toprule
Anchor-$11$ rectangle & $11\succ22\succ21\succ12$ & $22\succ11\succ21\succ12$ & Axis best\\\midrule
$\{11\}$ & 11 & 11 & 11\\
$\{11,21\}$ & 11 & 11 & 11\\
$\{11,12\}$ & 11 & 11 & 11\\
$\{11,12,21,22\}$ & 11 & 22 & 11\\\bottomrule
\end{tabular}
\end{center}
For the second ranking, matching the choice in the second row requires house 1 ahead of house 2, while matching the last row requires the opposite house order. A reference ranking can represent either choice separately, but no fixed reference ranking represents both. The first ranking, which is also nonseparable, has one fixed reference representation across every rectangle.

Every anchored rectangle is attainable as an opportunity set in the reference TTC market. In ordinary single-type TTC, remaining traders point to their favorite remaining object, objects point to their owners, and each directed cycle trades and leaves before pointing is repeated. The menu of agent $i$ in one type is the set of all objects she can obtain by varying her report while the other reports stay fixed. Reporting her own object first gives a self-cycle, so her menu contains $i$. Conversely, to obtain a prescribed menu $M_t$ containing $i$, let every other member of $M_t$ rank $i$ first and own object second, and every outsider rank her own object first. By pointing to any member, $i$ can close a cycle; the outsiders self-cycle and cannot be obtained. These reports generate exactly $M_t$. The reports for different types can be combined with any priority order in $\Lx$, hence all anchored rectangles are obtainable independently.

\noindent\textbf{Equivalent test.} If a bundle $x$ is weakly better than $e_i$ in every axis order and is weakly better than $y$ in every axis order, then $x\succ_i y$ whenever $x\ne y$. Full separability imposes componentwise dominance regardless of the anchor.

For the necessity of the equivalent test, suppose $x_t\succeq_i^t i$ and $x_t\succeq_i^t y_t$ for every $t$. The rectangle with $M_t=\{i,x_t,y_t\}$ includes both candidates and has $x$ as the vector of axis maxima. By \eqref{eq:anchor}, $x$ beats $y$ whenever they differ. For sufficiency, take the axis-best vector $x$ in an arbitrary anchored rectangle. The anchor is in it, so $x$ meets the first condition; every other cell $y$ meets the second. Each such $y$ is below $x$ in the full ranking. This proves that $x$ is the unique favorite. In the displayed matrix the componentwise endowment-improving region is $\{1,3\}\times\{1,2\}$; only comparisons from that region need this ordered-dominance test.

\section{Proof of Theorem \ref{thm:main}}
\subsection{Forcing the choice from an anchored menu}

We use three elementary facts about ordinary TTC with strict rankings: individual strategy-proofness (Roth, 1982), non-bossiness (Miyagawa, 2002), and the fact that an agent can keep her own object by ranking it first. For fixed reports of the other traders, the \emph{TTC menu} is the set of objects the agent can obtain by varying her own report. It contains her own object, truthful reporting gives her favorite in this menu, and the full allocation is fixed once her own object is fixed.

\noindent\textbf{Reference-domain result.} Let $f$ have the four properties on $\D$. By Feng et al. (2024, Theorem 1), its restriction to $\Lx^N$ is typewise TTC. Call a report in $\Lx$ a reference report.

\begin{lemma}[Menu forcing]\label{lem:forcing}
Fix agent $i$ and reference reports for all other agents. Let $M_t$ be $i$'s ordinary TTC menu in type $t$ under their marginal orders. At any report $R_i\in\D_i$, $f_i$ is the $R_i$-best bundle in $\prod_t M_t$. Moreover $f$ equals the full typewise TTC allocation associated with any reference report of $i$ attaining that bundle.
\end{lemma}
\begin{proof}
\textbf{Step 1: The menu (SP).} With the other agents' reference reports fixed, agent $i$ can combine arbitrary marginal rankings in a reference report. The attainable bundles from these reports therefore form exactly the product of the typewise TTC menus. Suppose a new report $R_i$ gave her a bundle $z$ outside this product. Choose a reference ranking with $z$ as its unique global favorite, and regard that reference ranking as her true preference. Truthful reporting gives a bundle inside the product, whereas reporting $R_i$ gives her $z$. This contradicts SP, so the menu cannot expand.

\textbf{Step 2: The chosen bundle (SP).} Now regard $R_i$ as her true preference. Every bundle in the old menu remains attainable through some reference report. Let $x$ be her favorite bundle in that menu. By Step 1 the mechanism must assign her a bundle in the menu. If it assigns any bundle other than $x$, she can obtain $x$ by reporting a suitable reference ranking, a strictly profitable deviation. Thus SP forces the mechanism to assign $x$ under $R_i$.

\textbf{Step 3: The full allocation (NB).} Take any reference report $L_i$ that attains $x$. Holding the other reports fixed, replacing $L_i$ by $R_i$ leaves agent $i$'s bundle unchanged. NB therefore leaves every other agent's bundle unchanged too. Because the reference profile is governed by typewise TTC, the complete allocation under $R_i$ equals that under the reference TTC profile.
\end{proof}

The proof uses SP twice and NB once (Table~\ref{tab:forcing}).
\begin{table}[H]\centering\small
\begin{tabular}{p{.23\linewidth}p{.28\linewidth}p{.37\linewidth}}
\toprule
Constraint & True type / report & Consequence\\\midrule
No enlargement (SP)& Reference type with outside bundle as top; compares truth with new report & All outcomes of the expanded mechanism lie in the old rectangle.\\
Best choice (SP)& New type; compares truth with a reference report attaining its favorite & New report receives its true favorite in the old rectangle.\\
Allocation lock (NB)& Hold chosen bundle fixed; compare new report and a reference report & Others' allotments equal the reference TTC allotments.\\\bottomrule
\end{tabular}
\caption{The three steps of menu forcing; $R_{-i}$ is fixed at reference reports.}
\label{tab:forcing}
\end{table}
The two SP comparisons reverse which type is treated as truthful; NB then determines the other agents' allotments.

The auxiliary reference report in this argument can depend on the other agents' reports. Lemma~\ref{lem:forcing} gives equality of entire allocations for that particular market. The next three subsections establish the conditions for a fixed, market-independent reference representation.

In particular the full allocation in Lemma~\ref{lem:forcing} is determined by $i$'s chosen bundle and the other agents' marginal orders, regardless of their type priorities. We next show why this choice must be independent across the component menus. The three-agent example illustrates the two constructions used in the general argument.

\subsection{A three-agent market: changing the house assignment through the car report}
Let $i=1$, $j=2$, and use houses and cars. The two other house reports are fixed:
\[
2: 1\succ2\succ3,\qquad 3:2\succ3\succ1.
\]
Agent 2 points to agent 1's house and agent 3 points to agent 2's house. Agent 1 can thus obtain any house by closing a trading cycle, so her house menu is $\{1,2,3\}$. Her choice of house 1 yields the identity assignment; her choice of house 3 yields $(3,1,2)$. In both cases the house reports of agents 2 and 3 are unchanged. Agent 2 strictly prefers her assigned house under the latter assignment.

In the car market agent 3 also ranks $2\succ3\succ1$. Agent 2 has two possible car orders. With $2\succ1\succ3$ she self-cycles; agent 3 then self-cycles. Agent 1 can obtain only her own car. With $1\succ2\succ3$, agent 2 points to 1 and agent 3 points to 2. The attainable cars for agent 1 become all three. In particular placing 3 first completes the cycle $1\to3\to2\to1$. We refer to these reports as closing and opening the car gate.

Take agent 1's strict preference to be
\[
33\succ11\succ32\succ23\succ22\succ13\succ12\succ21\succ31 .
\]
Her fixed true ranking has house axis $1\succ2\succ3$ and car axis $1\succ3\succ2$. With the gate closed, her favorite over $\{1,2,3\}\times\{1\}$ is $11$. With the gate open, her favorite over the full rectangle is $33$. Changing the car menu has changed the favorite house even though the house menu is fixed.

\begin{table}[H]\centering\small
\begin{tabular}{lcc}
\toprule
 & Closed car gate & Open car gate\\\midrule
Agent 2's house order & $1\succ2\succ3$ &$1\succ2\succ3$\\
Agent 2's car order & $2\succ1\succ3$ &$1\succ2\succ3$\\
Agent 3's house and car orders & $2\succ3\succ1$ &$2\succ3\succ1$\\
Agent 1's rectangle& $\{1,2,3\}\times\{1\}$ &$\{1,2,3\}^2$\\
Agent 1's favorite& $11$&$33$\\
House cycle for 1&$1\to1$&$1\to3\to2\to1$\\
Car cycle for 1&$1\to1$&$1\to3\to2\to1$\\\midrule
Full bundle allocation to 1&$(1,1)$&$(3,3)$\\
Full bundle allocation to 2&$(2,2)$&$(1,1)$\\
Full bundle allocation to 3&$(3,3)$&$(2,2)$\\\bottomrule
\end{tabular}
\caption{The same two other house orders support both outcomes. Agent 2 alone changes her reported car order.}
\label{tab:example}\end{table}
Lemma~\ref{lem:forcing} fixes the complete allocations in Table~\ref{tab:example} for every candidate mechanism. For example with the open gate, a reference report by agent 1 that places house 3 and car 3 first gives her $33$. It implements the displayed three-cycle in each type. Lemma~\ref{lem:forcing} gives $33$ under her actual ranking too, and non-bossiness forces the other two bundles. With the closed gate the reference report placing both endowed objects first gives her $11$ and the identity allocation, again forced under her actual ranking.

Suppose agent 2's true preference is houses-first lexicographic with the closed-gate car order. She receives $22$ when reporting truthfully. Reporting only a different car order while retaining the houses-first priority yields $11$. Her house has improved in her highest-priority type, so she strictly prefers the result despite the car change. This contradicts SP. The reports of agents 1 and 3 are fixed across this deviation; both reports of agent 2 belong to $\Lx$. The construction uses precisely the same owner to alter the car menu and to benefit from the change in the house assignment. It generalizes even when neither desired house is that owner's own object.

\subsection{Paths and gates}
In the single-type constructions below, merge each owner and her initial object into one vertex. A report placing object $k$ first draws an arrow to $k$ while both vertices remain in the market. If that object has already been assigned, the arrow moves to the highest-ranked remaining object. Every directed cycle is executed and its members are removed.

\begin{lemma}[Path]\label{lem:path}
Fix $i$, an owner $j\ne i$, and a menu $M$ containing $i,j$. For any pair of distinct elements of $M$, there are fixed reports of the other agents for which $M$ is the TTC menu of $i$, and choosing one element gives $j$ object $i$ whereas choosing the other gives $j$ object $j$. Agent $j$ ranks object $i$ ahead of object $j$.
\end{lemma}
\begin{proof}
Name the two choices $a,b$ so that $a\ne i$ and $b\ne j$: if one is $j$, designate it as $a$; otherwise take any non-$i$ choice as $a$. Give $j$ the first two positions $i,j$. If $a\ne j$, give owner $a$ the first two positions $j,a$. All other members of $M$ except $i$ rank $i$ first and their own objects second. Each owner outside $M$ ranks her own object first. Finish all rankings arbitrarily.

Each non-$i$ member of $M$ has an arrow path to $i$, and outsiders self-cycle. Reporting any member of $M$ first completes a cycle that gives $i$ that object; no outsider can be acquired. Thus the menu is exactly $M$. Reporting $a$ first completes the cycle $i\to a\to j\to i$ (or $i\to j\to i$ if $a=j$), and $j$ obtains object $i$. Reporting $b$ first makes $i$ self-cycle if $b=i$, or completes $i\to b\to i$ otherwise. Now $j$ has lost her first choice and keeps her own object. Non-bossiness gives these same full allocations for any reports by $i$ attaining the corresponding objects.
\end{proof}

\begin{lemma}[Gate]\label{lem:gate}
Fix $i\ne j$ and menus $A\subset B\subseteq N$ with $i\in A$ and $j\in B\setminus A$. There exist fixed reports of all agents except $i$ and $j$, and two reports of $j$, such that $i$'s TTC menu is $A$ under the first report and $B$ under the second.
\end{lemma}
\begin{proof}
Every member of $A\setminus\{i\}$ ranks $i$ first and own second. Every member of $B\setminus(A\cup\{j\})$ ranks $j$ first and own second. All outsiders rank own first. Let $j$'s first report place own object first, and her second place $i$ first and own second.

Under the second report every non-$i$ member of $B$ has a directed path to $i$, so each member is attainable by placing it first and all outsiders are unattainable. Under the first report $j$ self-cycles, and those following $j$ self-cycle once $j$ leaves. None can be reached in a trading cycle of $i$, who can still obtain each member of $A$ by a two-cycle or keep her own object. Thus the menus are exactly $A$ and $B$.
\end{proof}

\begin{table}[H]
\centering
\small
\setlength{\tabcolsep}{5pt}
\begin{tabular}{p{.46\linewidth}p{.46\linewidth}}
\toprule
Type $t$: allocation-changing path & Type $s$: gate controlled by $j$\\
\midrule
$i\to a\to j\to i$ ($a=j$ gives a two-cycle) & Closed: $j\to j$, $k\to j$ for followers $k$.\\
$j$ obtains object $i$. & After $j$ leaves, $k\to k$. Menu $A$.\\[5pt]
$i\to b\to i$ (or $i\to i$) & Open: $j\to i$, $k\to j$.\\
$j$ subsequently keeps object $j$. & Every follower has a path to $i$. Menu $B$.\\
\bottomrule
\end{tabular}
\caption{Two single-type constructions. The same agent $j$ benefits from a change of path in type $t$ and controls access to additional objects in type $s$. Outsiders self-cycle; the remaining members of $A$ point to $i$.}
\label{fig:pathgate}
\end{table}

\subsection{Cross-type independence of choice}
Fix agent $i$ and her ranking $R_i\in\D_i$. Type $t$ is the type whose chosen object we track; type $s\ne t$ is the type where we change the menu. Write $c_t(M)$ for the object of type $t$ in agent $i$'s favorite bundle from rectangle $M$. We show that $c_t(M)$ depends on $M_t$ alone. Agent $i$'s ranking remains fixed throughout; the menus change through other agents' reference reports.

If $M_t=\{i\}$ this is immediate. Otherwise choose any $j\in M_t\setminus\{i\}$ as the potential manipulator. Fix the menus of all types other than $s$. Consider a change in $s$ from $A$ to $B$, where $i\in A\subset B$ and $j\in B\setminus A$. Suppose this change alters the favorite $t$ coordinate. Apply Lemma~\ref{lem:path} to the two distinct chosen objects in $M_t$, with the same $j$. This fixes all other agents' marginal reports in type $t$, and has the property that $j$ obtains her preferred object $i$ under one chosen object and her own object under the other. Apply Lemma~\ref{lem:gate} in type $s$ to realize the two menus by varying only $j$'s marginal order in that type. Any remaining type menu is realizable by having its members other than $i$ rank $i$ first and outsiders rank own first.

Choose reference reports of the other traders that combine these marginal orders. Agent $j$ uses a lexicographic ranking with type $t$ highest in both profiles. By Lemma~\ref{lem:forcing}, agent $i$'s chosen bundle in each profile is the actual favorite of the corresponding anchored product menu and the allocation of $j$ in type $t$ is the one prescribed by Lemma~\ref{lem:path}. If the profile giving $j$ her own object is the true one, her alternative type-$s$ report gives her object $i$ in the highest-priority type. The change is profitable irrespective of all other coordinates, contrary to SP.

We have established invariance to every nested menu change of the above form. This is sufficient for invariance to an arbitrary change of the type-$s$ menu. Given any menu $K$ containing $i$, if $j\in K$, compare $K$ directly with $\{i\}$. If $j\notin K$, compare both $K$ and $\{i\}$ with $K\cup\{j\}$; in each comparison the larger menu contains $j$ while the smaller does not.
\[
\begin{array}{ccccc}
&K\cup\{j\}&&&\\[-3pt]
\nearrow&&\nwarrow&&\\[-3pt]
K&&\{i\}&&
\end{array}
\]
The two comparisons through the larger menu may use different reference profiles; both use the same fixed ranking $R_i$ and therefore identify the same choice from that menu. Thus replacing any type-$s$ menu by the endowment singleton leaves the chosen type-$t$ coordinate unchanged. The anchor remains in every rectangle throughout, and the target menu $M_t$ is never contracted. Repeating for every $s\ne t$, we obtain
\[
c_t(M)=\Best_{\succ_i^t}(M_t).
\]
This is \eqref{eq:anchor}. Since $i$ and $R_i$ were arbitrary, $\D_i\subseteq\D_i^*$ for every agent.

The path construction is what turns a failure of independent choice by one agent into an incentive problem for another. The gate lets that very same owner alter a whole set of alternatives in a different type. Considering the bridge through $K\cup\{j\}$ makes the argument apply to all menus, including those that never contain $j$ in type $s$.

\subsection{Existence and uniqueness}
Suppose now that every $\D_i$ is contained in $\D_i^*$. Read the axis orders from each reported ranking and run ordinary TTC independently in every type.

\paragraph{Strategy-proofness.}
When the other reports are fixed, their axes, and hence the ordinary TTC menus facing $i$, are fixed. Truthful reporting selects the axis maxima and \eqref{eq:anchor} identifies their vector as her true favorite of the rectangular menu. Every misreport produces some bundle in that same menu. None is preferred.

\paragraph{Individual rationality.}
Every component menu contains the initially owned object, by the self-cycle option. The rectangle therefore contains the endowment itself. Its true favorite is weakly preferred to the endowment.

\paragraph{Non-bossiness.}
A change of report that leaves an agent's own bundle intact leaves each of her typewise allotments intact. In each single-type TTC, non-bossiness fixes the complete typewise allocation. Combining these assignments fixes every bundle.

\paragraph{Unanimity.}
In the full object rectangle \eqref{eq:anchor} identifies the global favorite as the vector of axis tops. If the agents' global favorites can be assigned together, each type's top objects form a permutation. The pointing graph is then a collection of cycles and implements all first choices. The resulting allocation is unanimous. It follows from the earlier equivalence that the rule is also onto.

For uniqueness, use the preference replacement approach of Feng et al. (2024, proof of Theorem 2 and Appendix E), with the enlarged admissible domain. Induct on the number of non-reference reports at a profile. At zero the rule is fixed by Feng et al. (2024, Theorem 1). At a profile with at least one non-reference report, hold the others fixed and replace that report by every reference report in turn. By the induction hypothesis, these allocations equal endowment-axis TTC. The attainable bundles from such reports are exactly the product of ordinary TTC menus given the others' axis orders. The argument of Lemma~\ref{lem:forcing} still applies: SP forces the actual favorite in that product and NB forces the full allocation. The domain condition makes the favorite equal to the axis-TTC bundle. A reference report with marginal orders equal to the true axis orders attains it, so NB gives the prescribed full allocation. This finishes the proof of Theorem~\ref{thm:main}. \hfill$\square$

\begin{proposition}[Extension of the reference rule]
On any product domain containing $\Lx^N$, a strategy-proof and non-bossy extension of typewise TTC on $\Lx^N$ exists if and only if $\D_i\subseteq\D_i^*$ for every $i$. The extension is unique and equals endowment-axis TTC.
\end{proposition}
\begin{proof}
The menu-forcing, path, gate and cross-type arguments use only SP and NB after the reference rule has been fixed. They establish necessity; the SP and NB arguments for endowment-axis TTC establish existence. The same induction over non-reference reports establishes uniqueness.
\end{proof}

\section{Common domains and the role of ownership}
Theorem~\ref{thm:main} permits agent-specific domains. When every agent can report the same set of rankings, as in the original model of Feng et al., the largest common domain is
\[
\D^*=\bigcap_{i\in N}\D_i^*.
\]
A common domain has $\D_i=\D_j$ for all agents; individual reports may differ. Each allowed ranking must therefore satisfy the anchored-choice condition at every actual endowment bundle.

\begin{proposition}\label{cor:common}
If $n=1$ or $m=1$ or $(n,m)=(2,2)$, the largest common domain $\D^*$ equals $\Sx$. If $n,m\ge2$ and $(n,m)\ne(2,2)$, it strictly contains $\Sx$.
\end{proposition}

\begin{proof}
The trivial cases are immediate. For two agents and two types, consider any common-admissible ranking. Its global best bundle is the vector of axis tops at both anchors $(1,1)$ and $(2,2)$. Since both objects are available in either type, the two axis orders must agree in each type. These axes cover both possible contexts for the other coordinate. Hence both conditional marginal orders are independent of the other coordinate, which is separability.

For $n=3,m=2$, consider the following rank matrix (smaller ranks are preferred):
\[
\begin{array}{c|rrr}
 & C_1&C_2&C_3\\\hline
H_1&2&3&1\\
H_2&5&6&4\\
H_3&9&8&7
\end{array}
\]
Every bundle in row 1 beats every bundle in row 2, which in turn beats every bundle in row 3. At anchors 11 and 22 the best available house is in one of the first two rows, which have identical car orders. At anchor 33, car 3 is always available and is first in every row. Hence every owner's anchored choices satisfy \eqref{eq:anchor}. Yet $11\succ12$ and $32\succ31$, so the ranking is nonseparable.

For $n=2,m=3$, use the rank matrices below, where the two panels fix the third coordinate:
\[
\begin{array}{c|rr}
x_3=1&1&2\\\hline
1&2&4\\
2&8&7
\end{array}
\qquad
\begin{array}{c|rr}
x_3=2&1&2\\\hline
1&1&3\\
2&5&6
\end{array}
\]
At both actual anchors, the axis orders for types 1 and 2 are $1\succ2$, and for type 3 the order is $2\succ1$. For anchor 111 the axis-improving bundles are $112,111$; for 222 they are $112,122,212,222$. Each of these bundles beats every distinct bundle it axis-dominates, as one can read from the two matrices. Thus both anchors satisfy \eqref{eq:anchor}. However, $111\succ121$ and $221\succ211$, so the ranking is nonseparable.

To extend either example to a larger market, let $n_0,m_0$ be its base size. Assign each new object label to an original label, leaving the original labels unchanged. Formally, choose a surjection $\phi:N\to\{1,\ldots,n_0\}$ with $\phi(k)=k$ for $k\le n_0$. For a bundle $x$, first compare its projected bundle $(\phi(x_1),\ldots,\phi(x_{m_0}))$ using the base ranking. When two projections coincide, break the tie using any fixed separable lexicographic ranking over all actual objects and types.

At any actual endowment anchor, the projection of an anchored product menu onto the base labels is an anchored product menu at $e_{\phi(i)}$ in the base market. The base ranking selects its unique projection by independent axis maxima. Among bundles with that projection, the feasible fibers in each of the first $m_0$ coordinates are independent, and the extra coordinates are unrestricted within their menus. The lexicographic tie-break selects their componentwise maxima. These two stages are precisely the maximization of the new endowment-axis orders in each type: projected comparisons use the base axis orders, and equal projections use the tie-break's object order. Thus the lifted ranking satisfies \eqref{eq:anchor} at every actual anchor. The original conditional reversals persist when restricting to the base objects and holding extra coordinates fixed. This establishes strict inclusion for all larger sizes.
\end{proof}

The distinction has a natural ownership interpretation. An agent-specific domain may depend on which objects that agent holds; a common domain requires compatibility at the $n$ given initial bundles. A stronger convention would require that admissible rankings remain admissible after arbitrary independent permutations of the objects within each type. This effectively tests the choice condition at every possible endowment bundle: independently permuting owner labels across types changes which objects are initially held together.

For the preceding $3$-agent matrix, re-pair house 3 with car 1. At the resulting anchor $31$, the row and column orders favor car 2 over car 1 and house 1 over house 3. In the anchored rectangle $\{1,3\}\times\{1,2\}$ the axis favorite would be $12$, while the true favorite is $11$. Thus admissibility under the original physical endowments does not ensure admissibility under a reassignment of the car holdings.

\begin{proposition}\label{cor:neutral}
Let a common domain contain $\Sx$ and be closed under independent relabelings of objects in each type. The four axioms are compatible on its product domain if and only if it equals $\Sx$.
\end{proposition}
\begin{proof}
If the rule exists, Theorem~\ref{thm:main} implies the anchored-choice condition at every actual endowment for each admissible ranking. The relabeling closure then implies that this ranking satisfies the same condition at every possible anchor $e\in X$: map one actual endowment to $e$ by independent permutations across types and use the property for the relabeled ranking.

If a ranking is nonseparable, there must exist a type $t$, distinct objects $a,b$, and contexts $u,v$ for the other types such that $(a,u)\succ(b,u)$ and $(b,v)\succ(a,v)$. Indeed, if all conditional one-coordinate comparisons were invariant, changing one coordinate at a time would establish separability. Form a single rectangle with $M_t=\{a,b\}$ and $M_s=\{u_s,v_s\}$ for every $s\ne t$. Both $(a,u)$ and $(b,v)$ are in this rectangle and can serve as anchors. The anchored-choice condition at the first anchor makes $a$ the chosen $t$ coordinate; the condition at the second makes it $b$. This contradicts the unique favorite in the same rectangle. Thus all admissible preferences are separable. The separable domain is closed under independent relabelings and is admissible by Theorem~\ref{thm:main}.
\end{proof}

Relabeling the owners by the same permutation in every type keeps the original endowment pattern. Independent permutations, as in Proposition~\ref{cor:neutral}, can change which objects appear together in a bundle. This additional closure requirement restores full separability; ordinary symmetry across agents preserves the original ownership pattern.

\section{Discussion}
Separable preferences allow a designer to ask participants to rank each type independently. Our characterization identifies the precise larger class for which the same organization is possible when property rights are fixed: agents' choices from all independently attainable menus containing their endowment must be separable. This domain has a simple reporting interpretation. The designer may elicit rankings of individual types conditional on the agent retaining other endowments; under the identified preference restriction, these ranks suffice for the unique rule satisfying the four axioms. The necessity argument establishes the limit for any mechanism retaining the full reference domain and these axioms.

Eliciting the endowment-axis orders suffices conditional on the true rankings meeting the domain restriction; membership itself is a separate elicitation problem. Our necessity argument uses the full reference domain and independent choice of reports. Restricted type priorities or correlated admissible profiles may yield different extension boundaries. The common-domain and relabeling results explain how the extension depends on the initial property rights.

\makeatletter\renewcommand{\@biblabel}[1]{}\makeatother
\section*{Declaration of generative AI use}
Generative AI tools assisted with English-language editing, literature discovery, and final-stage stress testing and correctness checks of the theoretical analysis. The author independently reconstructed and checked all mathematical arguments and proofs reported in the manuscript, verified all citations and computational outputs, and takes full responsibility for the manuscript’s content. The tools used were OpenAI ChatGPT and Codex, and Google Gemini.


\begin{thebibliography}{99}\small\setstretch{1}
\bibitem{ak} Anno, H., and M. Kurino (2016). On the operation of multiple matching markets. \emph{Games and Economic Behavior} 100, 166--185.
\bibitem{cf} Coreno, J., and D. Feng (2026). Axioms for top trading cycles in multi-object reallocation. Working paper, February 4, arXiv:2404.04822v5.
\bibitem{feng25} Feng, D. (2025). Efficiency in multiple-type housing markets. \emph{Journal of Mathematical Economics} 119, 103136.
\bibitem{fkk} Feng, D., B. Klaus, and F. Klijn (2024). Characterizing the typewise top-trading-cycles mechanism for multiple-type housing markets. \emph{Games and Economic Behavior} 146, 234--254. \href{https://doi.org/10.1016/j.geb.2024.04.010}{https://doi.org/10.1016/j.geb.2024.04.010}.
\bibitem{gt} Goel, S., and Y. Tamura (2026). TTC Domains. Working paper, November 16, arXiv:2501.15422v5.
\bibitem{klaus08} Klaus, B. (2008). The coordinate-wise core for multiple-type housing markets is second-best incentive compatible. \emph{Journal of Mathematical Economics} 44, 919--924.
\bibitem{kqw} Konishi, H., T. Quint, and J. Wako (2001). On the Shapley--Scarf economy: the case of multiple types of indivisible goods. \emph{Journal of Mathematical Economics} 35, 1--15.
\bibitem{ma} Ma, J. (1994). Strategy-proofness and the strict core in a market with indivisibilities. \emph{International Journal of Game Theory} 23, 75--83.
\bibitem{mw} Manjunath, V., and A. Westkamp (2026). Marginal mechanisms for balanced exchange. Working paper, April 11, arXiv:2502.06499v2.
\bibitem{miyagawa} Miyagawa, E. (2002). Strategy-proofness and the core in house allocation problems. \emph{Games and Economic Behavior} 38, 347--361.
\bibitem{moulin} Moulin, H. (1995). \emph{Cooperative Microeconomics: A Game-Theoretic Introduction}. Princeton University Press.
\bibitem{papai} Pápai, S. (2003). Strategyproof exchange of indivisible goods. \emph{Journal of Mathematical Economics} 39, 931--959.
\bibitem{roth} Roth, A. E. (1982). Incentive compatibility in a market with indivisible goods. \emph{Economics Letters} 9, 127--132.
\bibitem{rp} Roth, A. E., and A. Postlewaite (1977). Weak versus strong domination in a market with indivisible goods. \emph{Journal of Mathematical Economics} 4, 131--137.
\bibitem{ss} Shapley, L., and H. Scarf (1974). On cores and indivisibility. \emph{Journal of Mathematical Economics} 1, 23--37.
\bibitem{sax} Sikdar, S., S. Adal\i, and L. Xia (2017). Mechanism design for multi-type housing markets. \emph{Proceedings of the AAAI Conference on Artificial Intelligence} 31, 684--690.
\bibitem{sax19} Sikdar, S., S. Adal\i, and L. Xia (2019). Mechanism design for multi-type housing markets with acceptable bundles. \emph{Proceedings of the AAAI Conference on Artificial Intelligence} 33, 2165--2172.
\bibitem{svensson} Svensson, L.-G. (1999). Strategy-proof allocation of indivisible goods. \emph{Social Choice and Welfare} 16, 557--567.
\bibitem{takamiya} Takamiya, K. (2001). Coalition strategy-proofness and monotonicity in Shapley--Scarf housing markets. \emph{Mathematical Social Sciences} 41, 201--213.
\bibitem{wako} Wako, J. (2005). Coalition-proof Nash allocation in a barter game with multiple indivisible goods. \emph{Mathematical Social Sciences} 49, 179--199.
\end{thebibliography}
\end{document}